\documentclass[preprint,authoryear,12pt]{elsarticle}

\usepackage[T1]{fontenc}
\usepackage{lmodern}
\usepackage{amsmath}
\usepackage{booktabs}
\usepackage{graphicx}
\usepackage{xcolor}
\usepackage{url}
\usepackage{xurl}
\usepackage[hidelinks]{hyperref}
\usepackage{microtype}
\newcommand{\RQ}[1]{\textbf{RQ#1}}
\newcommand{\answerbox}[1]{\par\medskip\noindent\fbox{\parbox{\dimexpr\linewidth-2\fboxsep-2\fboxrule\relax}{#1}}\par\medskip}

\journal{Journal of Systems and Software}

\begin{document}

\begin{frontmatter}

\title{Not Affected, Says Who? An Empirical Study of the Transparency and Verifiability of Vulnerability Exploitability eXchange (VEX) Claims}

\author[1]{Naveen Babu Narayanan Nair\corref{cor1}}
\ead{naveenbabunarayanannair@gmail.com}
\cortext[cor1]{Corresponding author}
\affiliation[1]{organization={Independent Researcher},
            city={Philadelphia}, state={PA}, postcode={19103}, country={USA}}

\begin{abstract}
\textbf{Context:} Software suppliers publish Vulnerability Exploitability eXchange (VEX) documents: machine-readable software artifacts that tell downstream tools a product is \emph{not affected} by a known vulnerability. Scanners and pipelines act on them automatically, so their quality decides which vulnerabilities engineers see.
\textbf{Objective:} We assess VEX artifacts as engineering outputs: are their claims explained, consistent across suppliers, verifiable, and stable over time?
\textbf{Method:} Using a tested open-source pipeline, we analyzed the complete VEX repositories of Red Hat, SUSE and Ubuntu, covering 94,681 vulnerabilities (CVEs) and over 108 million ``not affected'' statements, and compared suppliers on 69,938 shared CVEs.
\textbf{Results:} Red Hat uses one justification label for 99.6\% of its claims, and an estimated 23\% of its ``not affected'' CVEs state a specific reason; SUSE's VEX files give none, and Ubuntu gives no per-CVE note for 67\% of its CVEs. Suppliers disagree in 9.2--28.9\% of comparable cases, mostly ``not affected'' against ``fixed'', usually without explanation. Checkable claims mostly hold (Ubuntu's archive contradicts 0.48\% of its ``does not exist'' claims), but 99.4\% of Red Hat's ``component not present'' claims name a package it ships elsewhere on the same RHEL version, so consumers cannot check what the label refers to. Red Hat removed 281,259 VEX files without republishing them, and most timestamps appear to reflect regeneration rather than reassessment.
\textbf{Conclusion:} VEX artifacts are machine-readable but mostly unexplained and hard to check, which weakens the toolchains that consume them. We derive evidence requirements for producers, tool builders and regulators, and release our pipeline, tests and data.

\end{abstract}

\begin{keyword}
VEX \sep CSAF \sep mining software repositories \sep vulnerability management \sep software supply chain \sep transparency \sep trustworthiness
\end{keyword}

\end{frontmatter}

\section{Introduction}\label{sec:intro}

A vulnerability scanner that inspects a container image or a Linux server typically reports hundreds of known vulnerabilities (CVEs), many of which cannot be exploited in that product: the vulnerable code was never shipped, it was compiled out, or the installed version predates the flaw. The Vulnerability Exploitability eXchange (VEX) was created to close this gap. A VEX document is a machine-readable statement from a software supplier that a product is \emph{affected}, \emph{not affected}, \emph{fixed}, or \emph{under investigation} for a given vulnerability \citep{cisa2022vexusecases,cisa2023vexminimum}. VEX documents are software artifacts in their own right. Suppliers generate them from their release and vulnerability-management processes and publish them alongside their products; scanners such as Trivy and Grype apply them to filter findings automatically \citep{trivyvex,grypevex}. Regulation is beginning to rely on this kind of supplier communication: the EU Cyber Resilience Act requires manufacturers to handle and communicate vulnerabilities in the products they place on the market \citep{eu2024cra}, and US federal guidance promotes VEX alongside software bills of materials (SBOMs) \citep{eo14028,ntia2021sbom}.

A ``not affected'' statement is an \emph{explanation} that a supplier gives to two audiences at once: to a machine, which hides the finding, and to a human, who must decide whether to accept that the risk is gone. The VEX standards anticipate this. Both the OASIS Common Security Advisory Framework (CSAF) \citep{oasis2022csaf} and OpenVEX \citep{openvex} let a supplier attach one of five standard justifications (for example, \texttt{component\_not\_present} or \texttt{vulnerable\_code\_not\_present}) and a free-text impact statement to every ``not affected'' claim \citep{cisa2022vexjustifications,cisa2023vexminimum}. Whether suppliers use these fields, whether their claims agree with each other, and whether the claims can be checked against evidence are empirical questions that, to our knowledge, have not been studied at scale. Prior work examines VEX tools, VEX semantics, or vulnerability counts rather than the content of suppliers' published claims (Section~\ref{sec:related}).

This matters for trustworthiness. A wrong ``not affected'' claim can be worse than no claim: it silently removes a real vulnerability from every downstream dashboard and pipeline that trusts the supplier. It is also a software engineering problem. Like documentation \citep{aghajani2019docissues}, commit messages and SBOMs, VEX documents are artifacts whose quality determines whether the tools and people that depend on them can work correctly, and like those artifacts they can be studied systematically by mining the repositories in which they are published. Linux distributions are a particularly important case, because they underpin cloud, telecommunications, finance and energy systems, and because several distributors publish their complete VEX data openly.

We therefore conduct, to our knowledge, the first large-scale study of the content of VEX ``not affected'' claims across suppliers, mining the repositories of three major Linux distributors: Red Hat and SUSE, which publish CSAF VEX, and Ubuntu, which publishes OpenVEX. Our study answers four research questions:

\begin{description}
  \item[\RQ{1} (Transparency):] Do ``not affected'' claims explain \emph{why} the product is not affected?
  \item[\RQ{2} (Consistency and accountability):] When two suppliers assess the same CVE in the same upstream package, do they agree, and when they disagree, does the ``not affected'' side explain itself?
  \item[\RQ{3} (Verifiability):] Do claims whose justification can be checked automatically hold against evidence that the claim does not control?
  \item[\RQ{4} (Stability and governance):] How do claims change over time, and how are they withdrawn?
\end{description}

We find that an estimated 23\% of Red Hat CVEs with a ``not affected'' claim state a specific reason, and SUSE's VEX files give none. Suppliers disagree in 9.2--28.9\% of comparable cases, usually without explanation. The one checkable justification holds against Ubuntu's archive, but at Red Hat it names a package Red Hat ships elsewhere on the same version in 99.4\% of claims. Finally, Red Hat removed 281,259 VEX files without republishing them.

\noindent This paper makes the following contributions:
\begin{itemize}
  \item A dataset and measurement of more than 108 million product-level ``not affected'' statements mined from three suppliers' complete public VEX repositories, with snapshot hashes for replication (\RQ{1}).
  \item A transparent coding scheme that separates genuine explanations from boilerplate, severity commentary and templates, validated against an independent annotator's blind labels (\RQ{1}).
  \item A cross-supplier comparison at source-package level on 69,938 shared CVEs, showing how often suppliers disagree and whether disagreements are explained (\RQ{2}).
  \item A check of ``component not present'' claims against the suppliers' own archives and records, showing that the same justification label means different things at different suppliers (\RQ{3}), and evidence that VEX timestamps and withdrawal practices undermine the reliability of cached claims (\RQ{4}).
  \item A tested, open-source mining pipeline for collecting, parsing, comparing and checking VEX artifacts, and a set of evidence requirements for artifact producers, tool builders and regulators.
\end{itemize}

Section~\ref{sec:background} introduces the VEX formats and the three suppliers, Section~\ref{sec:design} describes the study design, and Section~\ref{sec:results} answers the research questions. Section~\ref{sec:discussion} discusses the implications, Section~\ref{sec:threats} the threats to validity, and Section~\ref{sec:related} related work; Section~\ref{sec:conclusion} concludes.

\section{Background}\label{sec:background}

\paragraph{VEX statuses and justifications}
VEX emerged from the software transparency effort of the US National Telecommunications and Information Administration (NTIA) and a working group coordinated by the Cybersecurity and Infrastructure Security Agency (CISA), which defined its use cases \citep{cisa2022vexusecases}, five justifications for ``not affected'' \citep{cisa2022vexjustifications}, and minimum requirements \citep{cisa2023vexminimum}. A VEX statement links a vulnerability, a product and a status: \emph{not affected}, \emph{affected}, \emph{fixed}, or \emph{under investigation}. For \emph{not affected}, the minimum requirements ask for either a justification or an impact statement. The five justifications are \texttt{component\_not\_present}, \texttt{vulnerable\_\allowbreak code\_\allowbreak not\_\allowbreak present}, \texttt{vulnerable\_\allowbreak code\_\allowbreak not\_\allowbreak in\_\allowbreak execute\_\allowbreak path}, \texttt{vulnerable\_\allowbreak code\_\allowbreak cannot\_\allowbreak be\_\allowbreak controlled\_\allowbreak by\_\allowbreak adversary} and \texttt{inline\_\allowbreak mitigations\_\allowbreak already\_\allowbreak exist}.

\paragraph{CSAF VEX}
CSAF 2.0 \citep{oasis2022csaf} defines a VEX profile. A document describes a product tree (products, components and the relationships between them), and for each vulnerability lists product identifiers under status keys such as \texttt{known\_not\_affected}, \texttt{known\_affected}, \texttt{fixed} and \texttt{recommended}. Justifications are expressed as \emph{flags}, impact statements as \emph{threats} of category \texttt{impact}, and free text as \emph{notes}.

\paragraph{OpenVEX}
OpenVEX \citep{openvex} is a lighter JSON format in which each statement names a vulnerability, one or more products (usually as package URLs, \emph{purls} \citep{purlspec}), a status, and optionally a justification, an impact statement and status notes.

\paragraph{The three suppliers}
Red Hat publishes one CSAF VEX file per CVE that relates to its portfolio, plus compressed archives, a change log and a deletion log \citep{redhatsecuritydata}. SUSE publishes CSAF VEX files per CVE and a compressed archive under a CC BY 4.0 license \citep{susecsaf}. Ubuntu publishes OpenVEX files per CVE and per security notice, generated from its CVE tracker \citep{ubuntuvex}.

\section{Study design}\label{sec:design}

We follow a mining-software-repositories design: we collect each supplier's complete published VEX repository, parse every document into statements, and answer each research question with a separate, tested analysis over the same snapshot.

\subsection{Data collection}
We downloaded the complete public VEX archive of each supplier on 27 November 2026 (UTC; Table~\ref{tab:data}). For each file we recorded its URL, size and SHA-256 hash, and for SUSE and Ubuntu also the server's \texttt{Last-Modified} date; Red Hat's archive is dated by its file name (\texttt{csaf\_vex\_2026-11-22}). For Red Hat we also collected the change log and the deletion log, and for SUSE its change log. We used only data that the suppliers publish openly; no proprietary or employer data were used. Statement counts reflect each supplier's granularity: Ubuntu's 92.7~million statements come from one statement per binary package, architecture and release, so we report CVE- and package-level results alongside raw counts.

\begin{table}[t]
\centering
\footnotesize
\caption{Dataset snapshots (Red Hat archive dated 22 Nov 2026; SUSE and Ubuntu archives last modified 26 Nov 2026). ``NA statements'' counts product-level \emph{not affected} statements.}
\label{tab:data}
\setlength{\tabcolsep}{4pt}
\begin{tabular}{llrr}
\toprule
Supplier & Format and archive & CVE files & NA statements \\
\midrule
Red Hat & CSAF 2.0, \texttt{csaf\_vex\_2026-11-22.tar.zst} & 78,003 & 6,914,568 \\
SUSE    & CSAF 2.0, \texttt{csaf-vex.tar.bz2} & 76,553 & 8,794,658 \\
Ubuntu  & OpenVEX, \texttt{vex-all.tar.xz} & 76,192$^{a}$ & 92,709,657 \\
\bottomrule
\multicolumn{4}{p{0.9\linewidth}}{\scriptsize $^{a}$ Documents in Ubuntu's per-CVE folder; 75,314 of them contain product-level statements (used in RQ2), and 75,310 of these carry a statement timestamp (used in RQ4).}
\end{tabular}
\end{table}

\subsection{Parsing}
We wrote a streaming parser that reads each archive without unpacking it and produces one row per (CVE, product, status) statement, plus one row per CVE holding its notes. For CSAF, a product listed under a relationship (for example, \emph{openssl as a component of Red Hat Enterprise Linux~9}) is resolved to its platform and component, and justifications and impact statements given for product groups are expanded to each member. We treat the CSAF status \texttt{recommended} as \emph{fixed}, because SUSE lists its fixed package versions only under that key. For OpenVEX we read products, sub-components, justifications, impact statements and status notes; for Ubuntu we read only the per-CVE folder, because the per-notice files repeat the same information. The whole pipeline is covered by an automated test suite of 409 tests, including tests against misbehaving servers and malformed documents. Every correction made during the study was checked by deliberately re-introducing the bug and confirming that a test failed (mutation checking), and the code went through six review rounds, each by a separate AI-assistant session that had not written the code (see the declaration on generative AI); every finding was fixed and retested.

\subsection{RQ1: coding explanations}
For each ``not affected'' statement we record whether it carries a justification label, a product-level impact statement, and whether its CVE carries a vendor note. A severity word on its own (``Moderate'') is not counted as an impact statement.

Red Hat places its human-written explanations in a CVE-level note titled ``Statement''. Because the presence of a note does not mean it explains anything, we coded each Statement into one of nine categories (plus \emph{none}, for CVEs without a Statement) with transparent rules (Table~\ref{tab:codes}). The rules were refined twice on random samples and are covered by unit tests; they were frozen before the validation sample was drawn. To validate them, an independent annotator, a colleague of the author who saw neither the rule-based labels nor the study's hypotheses, labeled a stratified random sample of 225 Statements (25 from each of the nine categories assigned to a Statement). We report the precision of each rule category against these labels, overall agreement and Cohen's $\kappa$. Because the sample is stratified, we also correct the corpus-wide shares: each rule category's CVEs are redistributed according to the annotator's labels for its 25 sampled items, with 95\% confidence intervals from 5,000 bootstrap resamples within each stratum. Statements the annotator marked as naming unaffected products without a reason are reported separately. The rules are validated on Red Hat Statements only; Ubuntu notes coded with the same rules are not separately validated. For Ubuntu, whose impact statements are drawn from a small set of fixed sentences, we treat a text as a \emph{template} when it is repeated across many CVEs.

\begin{table}[t]
\centering
\caption{Coding scheme for vendor Statements (RQ1). Only the first two categories give the reader a reason.}
\label{tab:codes}
\begin{tabular}{p{0.28\linewidth}p{0.62\linewidth}}
\toprule
Category & The statement\ldots \\
\midrule
specific\_reason & gives a concrete reason a product is unaffected (version, build configuration, not shipped) \\
dispute & argues the issue is not a security problem at all \\
blanket\_boilerplate & is the vendor-wide template ``does not affect any currently supported product'' \\
severity\_only & only states where the severity rating came from \\
severity\_rationale & explains the severity rating, not the non-exposure \\
fix\_or\_status & talks about fixes or support scope \\
description\_copy & repeats the vulnerability description \\
rejected & reports that the CVE was rejected \\
other / none & anything else / no statement \\
\bottomrule
\end{tabular}
\end{table}

\subsection{RQ2: comparing suppliers}
Comparing suppliers requires matching the same upstream software across different packaging conventions. We match at \emph{source-package} level. For SUSE, whose statements name binary packages, we take the source package from the purl's \texttt{upstream} qualifier; for Ubuntu we keep only rows whose purl has \texttt{arch=source}; for Red Hat binary RPMs we remove sub-package suffixes (\texttt{kernel-devel}~$\rightarrow$~\texttt{kernel}). Linux kernel packages, which every supplier names differently (\texttt{kernel}, \texttt{kernel-default}, \texttt{linux-aws}), are mapped to one key, excluding firmware and SUSE live-patch modules. Rows that name a whole product or image rather than a package are excluded. We also report two alternative matchings as sensitivity checks.

For each supplier and each (CVE, source package), we derive a single verdict over all of the supplier's products: \emph{mixed} if some products are not affected and others affected or fixed; otherwise \emph{investigating} if any product is under investigation; otherwise \emph{not affected} or \emph{vulnerable} (affected or fixed; \emph{fixed} means that a version was vulnerable and was patched, whereas \emph{not affected} claims that it never was). For each pair of suppliers we then classify every shared (CVE, package) as agreement, \emph{disagreement} (one not affected, the other vulnerable), \emph{partial} (a supplier is mixed), or \emph{undetermined}. When the ``not affected'' side's only justification is \texttt{component\_not\_present}, the supplier indicates that it does not ship the package; we report these cases separately rather than as disagreements, noting that at Red Hat the label's meaning is uncertain (Section~\ref{sec:rq3}). A disagreement is not necessarily an error, because suppliers may ship different versions of the same software. We therefore ask a second question: in each disagreement, does the ``not affected'' side explain its claim?

\subsection{RQ3: verifying checkable claims}\label{sec:method-rq3}
Most justifications cannot be checked from outside the supplier: confirming that vulnerable code is not present, or not in an execution path, needs the supplier's source and build. One justification can be checked: \texttt{component\_not\_present}, which asserts that a package is absent from a product. We verify such claims for two suppliers against evidence the claim does not control.

\paragraph{Ubuntu against its own archive}
Ubuntu uses \texttt{component\_not\_present} for packages that do not exist in a release's archive \citep{ubuntuvex}. Ubuntu also publishes, for every release including end-of-life ones, a source-package index for each archive component (\texttt{main}, \texttt{restricted}, \texttt{universe}, \texttt{multiverse}) and pocket (release, \texttt{-updates}, \texttt{-security}). A claim concerns a source package, so we check source names. Ubuntu also lists the binary packages built from that source; we map each binary statement to its source through the source statement of the same CVE, release and version, and never check a binary name directly, because a different source package can build a binary of the same name (in our data, \texttt{webkitgtk} builds binaries named like those of the absent \texttt{webkit}). Binary statements that cannot be mapped to exactly one source are reported separately.

We count each claim once per (release, source package, CVE), however many architectures and binary packages repeat it. A claim is \emph{contradicted} if the release's source indices list the package. Claims for releases served from private archives (Ubuntu Pro, FIPS, real-time and similar) cannot be checked publicly and are reported separately. As a control for the method, we apply the same test to packages Ubuntu lists as \emph{fixed} or \emph{affected}, which must exist in the release; a presence rate close to 100\% shows that the indices are complete enough for the test.

\paragraph{Red Hat against its own records}
Red Hat publishes SBOMs only for selected products, so we use a broader source of evidence: Red Hat's own VEX records. If Red Hat lists a package as \emph{fixed} or \emph{affected} on a major version of Red Hat Enterprise Linux (RHEL), the package ships in that version. We compare each \texttt{component\_not\_present} claim with this evidence at three levels of strictness: the same package on the same major version for any CVE; for the same CVE; and for the same CVE on the same platform and module stream (RHEL~8 and later ship some packages in several module streams, such as \texttt{virt:rhel} and \texttt{virt-devel:rhel}, which Red Hat assesses separately). The last two compare statements within the same CVE document; only the last also matches platform and module stream.

We map platforms to RHEL major versions by name (for example, ``Red Hat Enterprise Linux AppStream (v.~9)'' to RHEL~9) and restrict this check to RHEL itself, excluding layered products such as OpenStack, Satellite and JBoss; platform names that we cannot map are reported. A claim is a unique (CVE, RHEL major version, package), so a claim repeated for the Server, Workstation and Client variants counts once. Package names are compared exactly; architectures are ignored, so a claim on a binary package is compared with evidence on its source package of the same name. A match at the looser levels can have a benign cause, for example a package removed in a later minor release, or a label that refers to a part of the package rather than the package itself; we discuss this in Section~\ref{sec:threats}.

\subsection{RQ4: change and withdrawal}
We analyze two signals. First, the distribution of each document's last-updated date (the CSAF \texttt{tracking.current\_release\_date}; for Ubuntu, the statement timestamp): if many documents share a few dates, the date most likely reflects bulk regeneration rather than reassessment. Second, Red Hat's deletion log, which we join with the current archive to separate files that were deleted and re-published from files that were withdrawn for good. We did not analyze CSAF revision histories, which could separate reassessment from regeneration.

\section{Results}\label{sec:results}

\subsection{RQ1: Do ``not affected'' claims explain themselves?}\label{sec:rq1}

\paragraph{Justification labels}
All three suppliers fill the machine-readable fields differently (Table~\ref{tab:rq1labels}). Red Hat attaches a justification label to every one of its 6,914,568 ``not affected'' statements, but 99.6\% carry the same label, \texttt{vulnerable\_code\_not\_present}. The other four justifications together account for 27,554 statements (0.4\%). A label used on almost every claim does not distinguish one claim from another; it behaves like a default value rather than an explanation. SUSE attaches no justification, no impact statement and no note to any of its 8,794,658 ``not affected'' statements: the claim is a bare status. Ubuntu attaches both a justification (96.6\% \texttt{vulnerable\_code\_not\_present}, 3.4\% \texttt{component\_not\_present}) and an impact statement to every claim. The impact statements, however, are drawn from a small set of fixed sentences, for example ``This package (for the given release), while related to the CVE in some way, is not affected\ldots''.

\begin{table}[t]
\centering
\footnotesize
\setlength{\tabcolsep}{4pt}
\caption{What accompanies product-level ``not affected'' statements (RQ1). Percentages are of each supplier's statements unless marked.}
\label{tab:rq1labels}
\begin{tabular}{lrrr}
\toprule
 & Red Hat & SUSE & Ubuntu \\
\midrule
``Not affected'' statements & 6,914,568 & 8,794,658 & 92,709,657 \\
CVEs with at least one & 56,485 & 35,900 & 55,369 \\
With a justification label & 100\% & 0\% & 100\% \\
\quad most common label & 99.6\% & -- & 96.6\% \\
With a product-level impact statement & 0\%$^{a}$ & 0\% & 100\%$^{b}$ \\
With a CVE-level vendor note & 63.4\%$^{d}$ & 0\% & 32.8\%$^{c}$ \\
\bottomrule
\multicolumn{4}{p{0.85\linewidth}}{\scriptsize $^{a}$ The field holds only a severity word (``Moderate''). $^{b}$ Fixed template sentences. $^{c}$ Ubuntu's per-CVE tracker note, appended to the template as ``CVE Notes / justification''; present on 18,143 of 55,369 CVEs but on only 10.6\% of statements. $^{d}$ Share of statements whose CVE has a Statement; 68.0\% of CVEs have one (Table~\ref{tab:rq1valid}).}
\end{tabular}
\end{table}

\paragraph{What Red Hat's Statements say}
Red Hat's human-written explanations sit only in CVE-level ``Statement'' notes, so we coded them and validated the coding against an independent annotator's blind labels (Table~\ref{tab:rq1valid}). Of the 56,485 Red Hat CVEs with at least one ``not affected'' claim, 32.0\% have no Statement and a further 19.9\% share a single vendor-wide sentence: ``Red Hat Product Security has determined that this vulnerability does not affect any currently supported Red Hat product.'' After correction, an estimated 23.4\% (95\% CI 19.3--27.4\%) state a specific reason that a product is unaffected, such as ``Red Hat Enterprise Linux 9 is not affected by this flaw as the \texttt{xt\_u32} driver is not built'' (CVE-2023-39192). A further 3.6\% (0.7--6.4\%) name the unaffected products without saying why (``This issue does not affect the versions of Linux kernel as shipped with Red Hat Enterprise Linux 5 and Red Hat Enterprise Linux 6'', CVE-2014-1438); Table~\ref{tab:rq1valid} reports both (shares are rounded separately, here and below). Another 14.5\% discuss only severity, either where the rating came from (6.7\%) or why it was chosen (7.7\%), and 0.2\% dispute that the issue is a vulnerability.

The rules are precise where they assign a reason: 96\% of the Statements they label \texttt{specific\_reason} are confirmed as specific claims, and 76\% also say why. They miss many others, however. Red Hat's longer Statements typically explain the severity first and only then name the condition that limits exposure (``In default Red Hat Enterprise Linux installations, the debugfs filesystem\ldots''), and the rules stop at the severity sentence: 18 of the 25 sampled \texttt{severity\_rationale} Statements and 7 of the 25 \texttt{other} Statements give a specific reason. Overall agreement between rule and annotator labels on the stratified sample is 69.8\% (Cohen's $\kappa = 0.66$; 68.2\% when strata are weighted by their size), and the correction raises the share of CVEs coded as giving a specific reason from 17.9\% to 26.9\%, or 23.4\% when Statements without a stated reason are excluded. Rule-based figures for subsets, such as those in RQ2, therefore likely understate specific reasons.

\begin{table}[t]
\centering
\footnotesize
\caption{What Red Hat's CVE-level Statement tells the reader (RQ1): rule-based shares of the 56,485 CVEs with a ``not affected'' claim, rule precision against the annotator's blind labels (25 sampled Statements per category), and shares corrected with those labels (95\% bootstrap confidence intervals). The full confusion matrix is in the replication package (\texttt{rq1\_validation\_metrics.json}).}
\label{tab:rq1valid}
\begin{tabular}{lrrr}
\toprule
Category & Rule-based & Precision & Corrected (95\% CI) \\
\midrule
No Statement & 32.0\% & -- & 32.0\% \\
Specific reason & 17.9\% & 96\% & \\
\quad reason stated & & & 23.4\% (19.3--27.4) \\
\quad products named, no reason & & & 3.6\% (0.7--6.4) \\
Blanket boilerplate & 19.9\% & 100\% & 19.9\% \\
Severity rationale & 8.3\% & 8\% & 7.7\% (5.0--10.6) \\
Severity source only & 6.7\% & 100\% & 6.7\% \\
Description copy & 0.4\% & 56\% & 4.6\% (2.2--7.4) \\
Fix or status & 0.9\% & 76\% & 1.1\% (0.6--1.8) \\
Rejected CVE & 0.4\% & 96\% & 0.4\% \\
Dispute & 0.2\% & 92\% & 0.2\% \\
Other & 13.4\% & 4\% & 0.5\% (0.0--1.6) \\
\bottomrule
\end{tabular}
\end{table}

\paragraph{What Ubuntu's notes say}
Every Ubuntu ``not affected'' statement carries one of three fixed sentences. The one used for \texttt{vulnerable\_code\_not\_present} ends with a ``CVE Notes / justification'' field, which holds the CVE's note from Ubuntu's CVE tracker. The note is the same for every package of a CVE (no CVE has two different notes), so we coded it once per CVE with the same rules as Red Hat's Statements. The field is empty on 84.9\% of the 92.7~million statements and filled on 10.6\%; the other two sentences, used for 4.5\%, have no such field. Of the 55,369 CVEs with a ``not affected'' claim, 67.2\% have no note. Where a note exists it is mostly generic; the most frequent says that \texttt{chromium-browser} is only a wrapper for a snap (5,353 CVEs). Only 1,026 CVEs (1.9\%) carry a note that gives a specific reason.

\answerbox{\textbf{Answer to RQ1.} ``Not affected'' claims are almost never explained at the level where they are made. The structured justification field is either empty (SUSE), set to one value for nearly every claim (Red Hat), or filled from templates (Ubuntu). Individual explanations exist only at CVE level, and they rarely give a reason: an estimated 23.4\% of Red Hat's CVEs with a ``not affected'' claim and 1.9\% of Ubuntu's (rule-based, not validated) state a specific one.}

\subsection{RQ2: Do suppliers agree, and are disagreements explained?}\label{sec:rq2}

Red Hat, SUSE and Ubuntu publish product-level statements for 78,003, 63,467 and 75,314 CVEs respectively (94,681 in all),\footnote{SUSE's archive holds one file per CVE, 76,553 in all; 12,776 of them contain no vulnerability entry and a further 310 no product-level statement, leaving 63,467.} and 69,938 CVEs are assessed by at least two of them. Table~\ref{tab:rq2} reports the comparison at source-package level. A large share of matched pairs is \emph{partial}: one supplier's own releases disagree with each other, typically because an older release predates the flaw and a newer one was fixed. These cases are excluded from the rate.

\begin{table}[t]
\centering
\footnotesize
\setlength{\tabcolsep}{3.5pt}
\caption{Supplier agreement on the same CVE and source package (RQ2). The disagreement rate is out of comparable pairs (both suppliers give a single verdict). The remaining matched pairs are \emph{undetermined} because a supplier is still investigating (294, 2,729 and 3,485). RH = Red Hat; NA = not affected.}
\label{tab:rq2}
\scriptsize
\begin{tabular}{lrrrrrrr}
\toprule
Pair & Matched & Partial & \shortstack{Agree\\NA} & \shortstack{Agree\\vuln.} & Disagree & Rate & \shortstack{Not\\shipped} \\
\midrule
RH--SUSE   & 139,720 & 45,662 & 2,752 & 82,399 & 8,594 & 9.2\% & 19 \\
RH--Ubuntu & 40,365  & 29,757 & 1,219 & 4,636  & 1,894 & 24.4\% & 130 \\
SUSE--Ubuntu    & 40,982  & 32,083 & 485   & 3,332  & 1,552 & 28.9\% & 45 \\
\bottomrule
\end{tabular}
\end{table}

Suppliers disagree in 9.2\% (Red Hat--SUSE) to 28.9\% (SUSE--Ubuntu) of comparable cases. The direction is uneven: in 7,655 of the 8,594 Red Hat--SUSE disagreements it is Red Hat that says ``not affected'' while SUSE lists the package as affected or fixed, and in the Ubuntu pairs it is mostly Ubuntu that says ``not affected'' (1,200 of 1,894 against Red Hat; 1,305 of 1,552 against SUSE).

Most disagreements (73.5\%) set ``not affected'' against \emph{fixed}, the pattern expected when suppliers ship different versions or backport fixes; 14.5\% against \emph{affected} only, and 12.0\% against both. Observed agreement (90.8\%, 75.6\% and 71.1\%) is high mainly because most pairs agree that a package is vulnerable; corrected for chance, agreement is at best fair on the scale of \citet{landis1977kappa} (Cohen's $\kappa = 0.35$, $0.40$ and $0.24$). When Red Hat says ``not affected'', SUSE lists the package as vulnerable in 73.6\% of the pairs.

Cases where one supplier does not ship the package are rare (19 to 130; SUSE, which gives no justifications, never falls in this category) and are not counted as disagreements. The ordering of the pairs does not depend on how packages are matched: matching on exact binary package names gives 14.3\%, 27.7\% and 35.4\%, and matching on normalized names 13.7\%, 28.6\% and 35.9\%. The snapshots are also not simultaneous (Red Hat 22~November, SUSE and Ubuntu 26~November). Of the disagreements, 6.2\%, 5.3\% and $<$0.1\% (1 of 1,552) involve a CVE whose document is newer than the earlier snapshot; even if all of these were artifacts of the gap, the rates over the remaining CVEs would be at least 8.6\%, 23.4\% and 28.8\%. Because a newer date often appears to reflect regeneration rather than reassessment (RQ4), this over-counts the disagreements the gap could affect.

The packages with the most disagreements are user-facing applications with frequent upstream releases: \texttt{firefox} (1,369), \texttt{wireshark} (383), \texttt{libwebkit2gtk} (310) and \texttt{webkitgtk} (177). The Linux kernel accounts for only 2.5\% (306) of the 12,040 disagreements. Platform-specific flaws do not appear to explain them: of the 202 Firefox disagreements in which Red Hat says ``not affected'', only 5 (2.5\%) mention Windows, Android or macOS in the Statement or the CVE description.

\begin{figure}[t]
\centering
\includegraphics[width=0.9\linewidth]{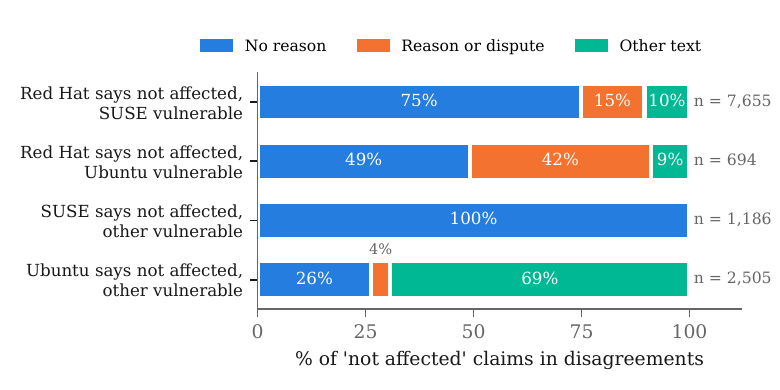}
\caption{When two suppliers disagree, does the ``not affected'' side explain its claim? Red Hat claims are coded from its Statements and Ubuntu claims from its CVE notes, with the same rules; SUSE gives no text. \emph{No reason}: no Statement or note; \emph{Other text}: text without a specific reason; \emph{Reason or dispute}: a specific reason or a dispute.}
\label{fig:rq2}
\end{figure}

\paragraph{Explanations in disagreements}
When suppliers disagree, what a security team needs is a reason. Figure~\ref{fig:rq2} shows that the ``not affected'' side of a disagreement usually gives none. Where Red Hat says ``not affected'' and SUSE lists the package as vulnerable, 75\% of Red Hat's claims have no Statement and 15\% give a specific reason (17\% after applying each rule category's corrected label distribution, which assumes the corpus-wide error rates); against Ubuntu, the figures are 49\% and 42\% (43\%). The reasons that are given are often precisely the version argument, for example ``This issue does not affect the version of wireshark as shipped with Red Hat Enterprise Linux 5 and 6''. SUSE's claims in these disagreements are never explained. Ubuntu's mostly carry a generic tracker note (73\% against Red Hat, 64\% against SUSE) or none (21\% and 31\%); 4\% give a specific reason.

\answerbox{\textbf{Answer to RQ2.} Suppliers disagree on 9.2--28.9\% of comparable package-level assessments of the same CVE. In most disagreements the supplier that says ``not affected'' gives no reason, so a consumer cannot tell a legitimate version difference from an error.}

\subsection{RQ3: Do checkable claims hold?}\label{sec:rq3}
Table~\ref{tab:rq3} summarizes both checks. The two suppliers use the same label in different senses.

\begin{table}[t]
\centering
\footnotesize
\caption{Checking ``component not present'' claims against the supplier's own data (RQ3). A claim is a unique (release, source package, CVE) for Ubuntu and (CVE, RHEL major version, package) for Red Hat.}
\label{tab:rq3}
\begin{tabular}{lr}
\toprule
\multicolumn{2}{l}{\textbf{Ubuntu: ``does not exist in the archive''} vs.\ public Sources indices} \\
\midrule
Statements & 3,196,499 \\
Claims & 143,649 \\
\quad private archive (not checkable) & 1,078 \\
\quad binary row not mappable to one source & 17,482 \\
Checked claims & 125,089 \\
\quad source package present in the archive & 600 (0.48\%) \\
Control: fixed/affected packages present & 99.90\% \\
\midrule
\multicolumn{2}{l}{\textbf{Red Hat: \texttt{component\_not\_present} on RHEL} vs.\ Red Hat's own records} \\
\midrule
Statements (claims) & 6,356 (5,565) \\
\quad with a 2025 or 2026 CVE ID & 5,514 (99.1\%) \\
Package fixed/affected on the same RHEL major, any CVE & 5,529 (99.4\%) \\
\quad \ldots for the same CVE & 128 (2.3\%) \\
\quad \ldots for the same CVE, platform and module stream & 6 (0.1\%) \\
\bottomrule
\end{tabular}
\end{table}

\paragraph{Ubuntu: the claims hold}
Ubuntu's 3.2~million ``does not exist'' statements reduce to 143,649 claims once architectures and binary packages are mapped to their source package. Of the 125,089 claims we can check, 600 (0.48\%) name a source package that Ubuntu's own archive lists for that release. They are concentrated in a few packages: kernel variants on Ubuntu 18.04 (\texttt{linux-hwe}, \texttt{linux-hwe-edge}, \texttt{linux-azure}, \texttt{linux-gcp}, \texttt{linux-oem}; 327 claims) and \texttt{firefox} on 14.04 and 16.04 (60). The control indicates that the indices are nearly complete: 99.90\% of the packages Ubuntu lists as fixed or affected are present. To check these contradictions independently, we drew a random sample of 20 and manually inspected each in Launchpad's publishing records and on Ubuntu's CVE pages. All 20 source packages were published in the release concerned, most still in its security or updates pocket (exact 95\% lower bound on the confirmation rate: 83\%). On the seven CVE pages we inspected, Ubuntu's own tracker lists the package as ``Ignored'' (three), ``Not in release'' (three) or ``Does not exist'' (one), so the VEX export appears to render several different tracker statuses as the same ``does not exist in the archive'' sentence.

\paragraph{Red Hat: the claims cannot be verified as written}
Red Hat used \texttt{component\_not\_present} on RHEL for 5,565 claims, 99.1\% of them for CVEs with 2025 or 2026 identifiers, although 2025 and 2026 identifiers account for only 43.3\% of all Red Hat CVEs with a ``not affected'' claim. This matches Red Hat's change log, which records that justifications from internal tracking tickets closed as ``not affected'' were added to VEX files from July~2025, with specific labels such as \texttt{component\_not\_present} from October~2025 \citep{redhat2026changelog}. In 99.4\% of these claims, the package named as ``not present'' is one that Red Hat itself lists as fixed or affected on the same RHEL major version for some CVE: the kernel, \texttt{rust}, \texttt{grafana} or \texttt{firefox} on RHEL~8 and 9. The label is therefore unlikely to mean that the package is absent from the product; one plausible reading is that it refers to a vulnerable part inside the package, which the VEX document does not name. At the strictest level, the same CVE, platform and module stream, only 0.1\% of claims are contradicted (below). A consumer that matches the claim to its installed package, as VEX tooling does, has no way to check it.

Contradictions within the same CVE document are rare. For 128 claims (2.3\%), the same CVE's document lists the package as fixed or affected on another stream of the same major version, mostly module streams that RHEL treats as separate: CVE-2025-23282 marks \texttt{qemu-kvm} in stream \texttt{virt:rhel} as not affected with \texttt{component\_not\_present} and the same package in \texttt{virt-devel:rhel} as affected. Only 6 claims (0.1\%) are contradicted on the same platform and stream; in the one we inspected (CVE-2025-39828), the \texttt{kernel-rt} source package is affected while every binary built from it is flagged \texttt{component\_not\_present}.

\answerbox{\textbf{Answer to RQ3.} Where a claim can be checked against public data, it mostly holds: 0.48\% of Ubuntu's ``does not exist'' claims are contradicted by its own archive. Even there, the export appears to merge distinct tracker statuses, including ``Ignored'', into this claim, which could suppress findings the supplier chose not to fix. Red Hat uses the same label differently: almost all of its claims name a package it ships elsewhere on the same RHEL version, so the label is unlikely to mean absence and a consumer cannot check what it refers to.}

\subsection{RQ4: How do claims change and disappear?}\label{sec:rq4}

\paragraph{Update dates}
A consumer might use a document's last-updated date to judge whether a claim is current. In all three feeds old claims carry recent dates, and Red Hat's and Ubuntu's dates also cluster on a few days (Table~\ref{tab:rq4}). In Red Hat's feed, 67.8\% of the 78,003 files carry one of just five dates (16,316 files share 7~November~2026); in Ubuntu's, 76.4\% do (21,803 share 24~November~2026). As a result, old claims look new: 54.4\% of Red Hat's ``not affected'' CVEs whose identifiers date from 2015 or earlier carry a 2026 date, as do 94.4\% of SUSE's and all of Ubuntu's.

\begin{table}[t]
\centering
\footnotesize
\caption{Clustering of last-updated dates (RQ4).}
\label{tab:rq4}
\begin{tabular}{lrrrr}
\toprule
Supplier & CVE files & \shortstack{Distinct\\dates} & \shortstack{On top\\5 dates} & \shortstack{Old NA CVEs\\dated 2026$^{a}$} \\
\midrule
Red Hat & 78,003 & 247 & 67.8\% & 54.4\% \\
SUSE    & 76,553 & 566 & 24.5\% & 94.4\% \\
Ubuntu  & 75,310 & 107 & 76.4\% & 100\% \\
\bottomrule
\multicolumn{5}{l}{\scriptsize $^{a}$ CVEs with an ID from 2015 or earlier that carry a ``not affected'' claim.}
\end{tabular}
\end{table}

\begin{figure}[t]
\centering
\includegraphics[width=0.9\linewidth]{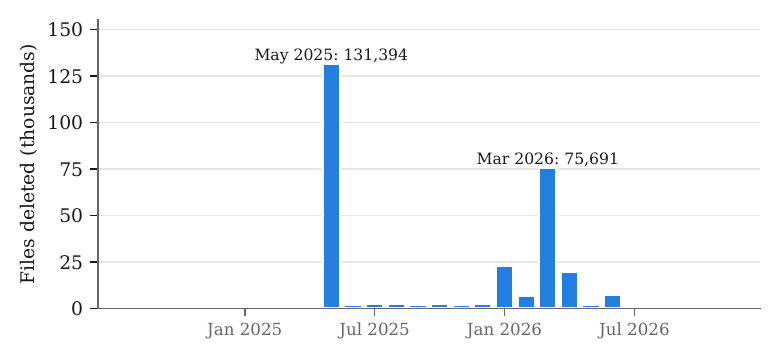}
\caption{Red Hat VEX files deleted per month, August 2024 to November 2026 (RQ4).}
\label{fig:rq4}
\end{figure}

\paragraph{Withdrawal}
Red Hat's deletion log lists 281,401 VEX files (each a unique file) deleted between 20~August~2024 and 26~November~2026. We compare each deletion with the archive snapshot of 22~November~2026. Of the 281,317 files deleted before that date, 58 were re-published and 281,259 are gone, 3.6 times the 78,003 files the feed contains today; the remaining 84 were deleted after the snapshot, so the snapshot cannot tell whether they return. The deletions came in two waves, 131,394 files in May~2025 and 75,691 in March~2026 (Figure~\ref{fig:rq4}), and mostly concern recent CVEs (2019--2026), judged by the CVE identifiers in their file names. Red Hat's change log does not explain these two waves. It records that files which can no longer be updated are deleted automatically (since April 2024) and, in June 2026, announces the removal of files generated solely from CVE program data with a generic ``not affected'' statement \citep{redhat2026changelog}; the deletion log shows only 7,345 removals in June 2026 and few afterward. We cannot inspect the deleted files, so we do not know what they claimed. Whatever their content, the withdrawal is visible only as a line in a separate file: the VEX format itself carries no record that a claim was retracted, so a consumer that cached the feed and does not process the deletion log keeps relying on claims the supplier no longer publishes.

\answerbox{\textbf{Answer to RQ4.} VEX timestamps appear largely to record when a file was regenerated, not when a claim was reassessed, so they cannot tell a consumer whether a claim is current. Claims are withdrawn by deleting files, at a scale larger than the current corpus, and the withdrawal leaves no trace in the VEX documents themselves.}

\section{Discussion}\label{sec:discussion}

\subsection{A ``not affected'' claim is an explanation, and most claims explain little}
Research on explanation holds that people want to know \emph{why} something holds and that good explanations are contrastive and selective, focused on the facts that matter for the case at hand \citep{miller2019explanation}. For security decisions we add a third property: the reader must be able to check the explanation. Measured against these properties, the claims we studied mostly fail. They are rarely specific: the justification field is empty, constant, or templated (RQ1). They rarely say why: in most disagreements the ``not affected'' side gives no reason (RQ2). And they rarely let the reader check anything: the claims carry no pointer to the evidence behind them, such as the version range or build option that removes the vulnerable code. The consequence is that a VEX feed can satisfy the letter of the minimum requirements, which ask for a justification \emph{or} an impact statement \citep{cisa2023vexminimum}, while giving a security team little it can use to decide whether to trust a suppression. We call this a \emph{compliance--transparency gap}: the format is filled in, but the explanation is missing.

\subsection{Why suppliers disagree}
Two correct assessments can differ, because suppliers backport fixes, ship different versions and build with different options. The problem our data reveal is not that suppliers disagree, but that a consumer usually cannot tell a legitimate difference from a mistake, because the claim does not say which it is; checking disagreements against the versions each supplier ships is future work.

\subsection{Implications for software engineering}
A VEX document can be valid against its schema and still fail its consumers, as RQ1 and RQ4 show. The problems we found are therefore mainly process problems, in how suppliers generate, review and retire these artifacts, though two of them (assessment dates and retraction) also need format support. Two lessons carry over to other machine-consumed artifacts such as SBOMs and provenance attestations. First, artifacts that drive automated decisions need content-level quality checks in the producer's pipeline, not only schema validation; our checks (label diversity, specific reasons, cross-supplier disagreements, verifiability against the supplier's own records) can run as such gates. Second, consuming pipelines should treat these artifacts as untrusted input and keep their provenance, so that a suppression can be traced to the claim, and the claim to its evidence.

\subsection{Implications for suppliers}
Three changes would make supplier claims explainable using information suppliers already hold.
\begin{itemize}
  \item \textbf{Give the reason where the claim is made.} The label should reflect the actual reason, and a one-line impact statement should name the concrete fact, for example ``vulnerable function introduced in 3.1; this product ships 3.0.7''.
  \item \textbf{Point to evidence.} Where the reason is a version boundary or a build configuration, the claim can cite the fixing or introducing commit, the shipped version, or the build flag. This turns a statement into something a consumer can check automatically.
  \item \textbf{Make withdrawal explicit.} Red Hat removed 281,259 files without republishing them (RQ4). A retracted claim should remain visible as retracted, with a date and a reason, rather than disappear.
\end{itemize}

\subsection{Implications for tool builders and security teams}
Scanners that consume VEX should treat a ``not affected'' claim as an assertion to weigh, not as ground truth. Concretely, tools can (i) flag claims with no specific reason, (ii) surface cross-supplier disagreements instead of silently applying one supplier's view, (iii) process deletion logs so that withdrawn claims stop suppressing findings, and (iv) avoid using a document's last-updated date as a proxy for when a claim was last assessed, since in all three feeds old claims carry recent dates. Security teams in regulated sectors can ask suppliers for these properties during procurement.

\subsection{Implications for standards and regulation}
The EU Cyber Resilience Act makes vulnerability handling and communication a legal obligation for manufacturers \citep{eu2024cra}, and industry expects CSAF-based VEX to be a key enabler of compliance \citep{openssf2026stateofvex}. Our results suggest that format compliance alone will not produce transparency. Table~\ref{tab:requirements} lists evidence requirements that standards bodies and market-surveillance authorities could consider. Each requirement addresses a gap we measured, and the presence of each can be checked automatically; judging its content needs coding such as ours, and checking the evidence itself requires that it be machine-checkable \citep{qian2026certvex}.

\begin{table}[t]
\centering
\footnotesize
\caption{Evidence requirements suggested by our findings. The presence of each can be checked automatically.}
\label{tab:requirements}
\begin{tabular}{p{0.30\linewidth}p{0.30\linewidth}p{0.30\linewidth}}
\toprule
Requirement & Gap it addresses & Finding \\
\midrule
A per-claim reason that is not a constant default & Labels carry no information & RQ1 \\
An impact statement naming the concrete fact (version, configuration, absence) & Templates and empty fields & RQ1 \\
A link to checkable evidence (version range, commit, build flag, SBOM) & Unexplained disagreements & RQ2 \\
A separate \emph{assessment date}, distinct from the document date & Timestamps appear to reflect regeneration & RQ4 \\
An explicit, dated \emph{retracted} status & Withdrawal by deletion, outside the documents & RQ4 \\
\bottomrule
\end{tabular}
\end{table}

\section{Threats to validity}\label{sec:threats}

\paragraph{Construct validity}
Our measure of explanation depends on how we read each field. We count a severity word as no impact statement, and we treat Ubuntu's fixed sentences as templates while coding its per-CVE notes; both decisions are documented and can be reversed in the released scripts. We treat SUSE's \texttt{recommended} status as \emph{fixed}, because SUSE lists its fixed package versions there; if some of these entries list versions that were never vulnerable, part of the Red Hat--SUSE disagreement would reflect this mapping rather than a different assessment. The coding of Red Hat Statements is rule-based. We mitigate this with transparent rules, unit tests for each category, two refinement rounds on random samples, and a blind validation sample of 225 Statements labeled by an independent annotator without access to the rule-based labels or the study's hypotheses; the codebook, the sample and all labels are released so that others can recode them. The validation showed that the rules undercount specific reasons, so we report corrected shares; the remaining uncertainty is reflected in their confidence intervals. These bootstrap intervals have zero width for categories whose 25 sampled Statements were all coded correctly; exact binomial intervals put the rules' precision there at 86\% or more, so the boilerplate share could be as low as 17.1\% rather than 19.9\%. A single annotator cannot measure inter-rater reliability between humans; a second independent annotator would strengthen the coding. A CVE-level Statement may explain some products and not others; we therefore report the share of CVEs with a specific reason, which is an upper bound on per-product explanation.

\paragraph{Internal validity}
Comparing suppliers requires matching packages across naming conventions. Our source-package matching relies on purl qualifiers, architecture fields and suffix rules, and aliases kernel packages across suppliers; mismatches could create false agreements or disagreements. We tested the matching on real package names from all three suppliers, excluded rows that name products rather than packages, and repeated the comparison with exact binary package names and with normalized names: the rates change (to 13.7--35.9\%), but the ordering of the supplier pairs does not. Aggregating a supplier's products into one verdict per package hides within-supplier variation; we report these cases as \emph{partial} rather than forcing them into agreement or disagreement. The main limitation of RQ2 is that we did not compare the versions each supplier ships: most disagreements set ``not affected'' against \emph{fixed}, which a version or backport difference can explain.

For RQ3, a contradiction is strong but not conclusive evidence of a wrong claim. An Ubuntu index may list packages that were later superseded in a release's pockets, so a package removed from a release after an update would count as present; Red Hat's records cover a whole major version, so a component dropped in a later minor release could make a correct claim look contradicted. Both effects make our contradiction rates upper bounds, which is why we also report the control check and a same-CVE, same-platform, same-module-stream comparison. For Red Hat we ignore architectures, so a binary package may be compared with its source package, and our reading of its label as referring to part of a package is our inference, not the supplier's statement.

For RQ4, deleted Red Hat files cannot be inspected, so our account of them rests on the deletion and change logs. We have not yet confirmed our interpretations, in particular of Red Hat's label use and Ubuntu's status mapping, with the suppliers.

\paragraph{External validity}
We study three Linux distributors, which publish complete, openly accessible feeds in two formats (CSAF and OpenVEX). Other suppliers, such as commercial software vendors, or other formats such as CycloneDX VEX, may behave differently. Linux distributions are, however, among the most widely deployed software, and Red Hat and openSUSE are among the suppliers already publishing CSAF VEX \citep{openssf2026stateofvex}.

\paragraph{Reliability}
VEX feeds change daily. We recorded the SHA-256 hash of every downloaded file and release all scripts, tests and derived results, so every reported number can be regenerated from the released results, and the full pipeline can be rerun on the same or a newer snapshot. Statement counts depend on each supplier's product granularity (Ubuntu lists one statement per binary package, architecture and release), so we report CVE-level and package-level measures alongside raw counts.

\section{Related work}\label{sec:related}

\paragraph{VEX and its tools}
Research on VEX is recent. \citet{churakova2025vexed} ran seven VEX-generation tools on container images and found largely inconsistent outputs, with differences in the underlying vulnerability databases having the greatest effect. \citet{rasheed2026hidden} show with controlled benchmarks that SBOM-based scanners handle hidden dependencies and component variants inconsistently, which affects the scope of VEX suppressions. Both studies examine \emph{tools} on test inputs. \citet{xiao2026vexage} argue conceptually that ``not affected'' claims age: a consumer cannot falsify them without new evidence, and cached statements carry no expiry; our RQ4 measures how a large feed actually changes and withdraws claims. \citet{qian2026certvex} propose attaching machine-replayable reachability evidence to ``not affected'' statements, which addresses the verifiability gap that our RQ1 and RQ3 quantify. \citet{ruohonen2025redhat} use Red Hat's VEX archive to model trends in the number of vulnerable products and components over time; they do not analyze ``not affected'' claims, their justifications, or other suppliers. An industry report based on structured conversations with producers, maintainers and tool vendors finds VEX adoption slowly gathering momentum but distribution fragmented, with trust often resting on where a file is hosted rather than on verification \citep{openssf2026stateofvex}. To our knowledge, no prior study measures the content of suppliers' published VEX claims at scale, compares suppliers with each other, or examines how claims change and are withdrawn. We checked this with searches of Semantic Scholar, OpenAlex, SciSpace, arXiv and the web for VEX, CSAF, OpenVEX and ``not affected'' in November 2026.

\paragraph{SBOMs and software transparency}
\citet{xia2023sbom} studied SBOM practice and its challenges through practitioner surveys and interviews, identifying gaps between SBOM promises and practice, and \citet{stalnaker2024bomsaway} surveyed 138 practitioners and found challenges in SBOM content, tooling, maintenance and verification. Mining GitHub, \citet{nocera2025sbomadoption} found that only a limited fraction of the SBOMs published by open-source projects contain the minimum recommended information. VEX complements SBOMs by stating which listed vulnerabilities matter; our study provides the corresponding empirical picture for the VEX side.

\paragraph{Quality and consistency of vulnerability information}
\citet{dong2019inconsistencies} showed that public vulnerability reports often disagree about which software versions are affected. \citet{thompson2025patchwork} analyzed the security advisories of 718 organizations and found them unevenly available and inconsistent, and \citet{wunder2024csaf} found that CSAF, the format two of our suppliers use, is still rarely used. Vulnerable-version data are often inaccurate, even in the National Vulnerability Database (NVD) \citep{nguyen2013nvd,anwar2022nvd}, and techniques such as V-SZZ refine affected version ranges from fixing commits \citep{bao2022vszz}. Our RQ2 finds a related problem one step later in the chain: suppliers disagree about whether their own products are affected, and rarely explain why.

\paragraph{Whether a known vulnerability matters}
A long line of work asks whether a vulnerable dependency is exploitable in a given product, using code-centric and usage-based analysis \citep{ponta2018beyond} or by counting only the dependencies that matter \citep{pashchenko2018vulnerable}. ``Not affected'' claims are the supplier's published answer to this question. Our results show how rarely that answer is accompanied by the kind of evidence such analyses produce.

\section{Conclusion}\label{sec:conclusion}

VEX is meant to reduce the noise of vulnerability scanning by letting suppliers say which vulnerabilities do not matter. VEX documents are software artifacts that automated toolchains act on, and we assessed their quality by mining more than 108 million ``not affected'' statements published by Red Hat, SUSE and Ubuntu. The claims are machine-readable, but rarely explainable: justification fields are empty, constant or templated, and an estimated 23\% of Red Hat's CVEs with a ``not affected'' claim state a specific reason. Suppliers disagree in 9.2--28.9\% of comparable cases, usually without explanation. Most timestamps appear to reflect regeneration rather than reassessment, and claims are withdrawn by deletion, recorded only in a separate log, at a scale larger than the published corpus. Claims that can be checked mostly hold, but the same justification label means ``the package is not shipped'' at Ubuntu and, at Red Hat, apparently ``an unnamed part of a shipped package is absent'', which a consumer cannot verify from the VEX document.

These results cover three Linux distributors and rest on a single annotator's validation of the explanation coding; we have not yet tested whether disagreements reflect the versions each supplier ships, or confirmed our findings with the suppliers.

These findings matter for the trustworthiness of the software supply chain, because every scanner and pipeline that trusts a ``not affected'' claim hides a finding from the people responsible for security. We propose five checkable evidence requirements for artifact producers, tool builders and regulators, and release our mining pipeline, tests and derived datasets so that others can extend the study to further suppliers, formats and artifact types such as SBOMs. Future work includes verifying claims against SBOMs and shipped versions at scale, mining CSAF revision histories to separate reassessment from regeneration, measuring which findings each feed suppresses on real images and how scanners act on conflicting claims, and asking security teams how they decide whether to trust a suppression.

\section*{Data availability}
All data are public vendor feeds. The collection, parsing and analysis scripts, the test suite (409 tests), the derived results, the validation labels and the SHA-256 hashes of every downloaded file are available at \url{https://github.com/nbn07/vex-study} and archived on Zenodo at \url{https://doi.org/10.5281/zenodo.24955080} (release v1.0.3). The raw feeds are not redistributed: their download dates and hashes are recorded, and a rerun on a new download gives approximate results because the feeds change daily. Code is released under MIT; results and labels under CC BY 4.0, except files derived from Ubuntu data, which are under CC BY-SA 4.0.

\section*{Acknowledgements}
The author thanks a colleague who independently labeled the validation sample of Red Hat Statements without access to the rule-based labels or the study's hypotheses.

\section*{Declaration of competing interest}
The author declares that he has no known competing financial interests or personal relationships that could have appeared to influence the work reported in this paper.

\section*{Funding}
This research did not receive any specific grant from funding agencies in the public, commercial, or not-for-profit sectors.

\section*{CRediT authorship contribution statement}
\textbf{Naveen Babu Narayanan Nair:} Conceptualization, Methodology, Software, Validation, Formal analysis, Investigation, Data curation, Visualization, Writing -- original draft, Writing -- review \& editing.

\section*{Declaration of generative AI and AI-assisted technologies in the manuscript preparation process}
During the preparation of this work the author used Claude (Anthropic) to help write and test the data collection and analysis scripts, to review that code, to search for and summarize related documentation, and to draft and edit the text, and to write the scripts that generate the figures; no figure was generated by an AI model. After using this tool/service, the author reviewed and edited the content as needed and takes full responsibility for the content of the published article.

\bibliographystyle{elsarticle-harv}
\bibliography{references}

\begin{thebibliography}{35}
\expandafter\ifx\csname natexlab\endcsname\relax\def\natexlab#1{#1}\fi
\providecommand{\url}[1]{\texttt{#1}}
\providecommand{\href}[2]{#2}
\providecommand{\path}[1]{#1}
\providecommand{\DOIprefix}{doi:}
\providecommand{\ArXivprefix}{arXiv:}
\providecommand{\URLprefix}{URL: }
\providecommand{\Pubmedprefix}{pmid:}
\providecommand{\doi}[1]{\href{http://dx.doi.org/#1}{\path{#1}}}
\providecommand{\Pubmed}[1]{\href{pmid:#1}{\path{#1}}}
\providecommand{\bibinfo}[2]{#2}
\ifx\xfnm\relax \def\xfnm[#1]{\unskip,\space#1}\fi
\bibitem[{Aghajani et~al.(2019)Aghajani, Nagy, Vega-M{\'a}rquez,
  Linares-V{\'a}squez, Moreno, Bavota and Lanza}]{aghajani2019docissues}
\bibinfo{author}{Aghajani, E.}, \bibinfo{author}{Nagy, C.},
  \bibinfo{author}{Vega-M{\'a}rquez, O.L.},
  \bibinfo{author}{Linares-V{\'a}squez, M.}, \bibinfo{author}{Moreno, L.},
  \bibinfo{author}{Bavota, G.}, \bibinfo{author}{Lanza, M.},
  \bibinfo{year}{2019}.
\newblock \bibinfo{title}{Software documentation issues unveiled}, in:
  \bibinfo{booktitle}{Proceedings of the 41st International Conference on
  Software Engineering (ICSE)}, pp. \bibinfo{pages}{1199--1210}.
\newblock \DOIprefix\doi{10.1109/ICSE.2019.00122}.
\bibitem[{{Anchore}(2026)}]{grypevex}
\bibinfo{author}{{Anchore}}, \bibinfo{year}{2026}.
\newblock \bibinfo{title}{Grype documentation: Filter scan results}.
\newblock
  \bibinfo{howpublished}{\url{https://oss.anchore.com/docs/guides/vulnerability/filter-results/}}.
\newblock \bibinfo{note}{Accessed 28 November 2026}.
\bibitem[{Anwar et~al.(2022)Anwar, Abusnaina, Chen, Li and
  Mohaisen}]{anwar2022nvd}
\bibinfo{author}{Anwar, A.}, \bibinfo{author}{Abusnaina, A.},
  \bibinfo{author}{Chen, S.}, \bibinfo{author}{Li, F.},
  \bibinfo{author}{Mohaisen, D.}, \bibinfo{year}{2022}.
\newblock \bibinfo{title}{Cleaning the {NVD}: Comprehensive quality assessment,
  improvements, and analyses}.
\newblock \bibinfo{journal}{IEEE Transactions on Dependable and Secure
  Computing} \bibinfo{volume}{19}, \bibinfo{pages}{4255--4269}.
\newblock \DOIprefix\doi{10.1109/TDSC.2021.3125270}.
\bibitem[{{Aqua Security}(2026)}]{trivyvex}
\bibinfo{author}{{Aqua Security}}, \bibinfo{year}{2026}.
\newblock \bibinfo{title}{Trivy documentation: Vulnerability exploitability
  exchange ({VEX})}.
\newblock
  \bibinfo{howpublished}{\url{https://trivy.dev/docs/dev/supply-chain/vex/}}.
\newblock \bibinfo{note}{Accessed 28 November 2026}.
\bibitem[{Bao et~al.(2022)Bao, Xia, Hassan and Yang}]{bao2022vszz}
\bibinfo{author}{Bao, L.}, \bibinfo{author}{Xia, X.}, \bibinfo{author}{Hassan,
  A.E.}, \bibinfo{author}{Yang, X.}, \bibinfo{year}{2022}.
\newblock \bibinfo{title}{{V-SZZ}: Automatic identification of version ranges
  affected by {CVE} vulnerabilities}, in: \bibinfo{booktitle}{Proceedings of
  the 44th International Conference on Software Engineering (ICSE)}, pp.
  \bibinfo{pages}{2352--2364}.
\newblock \DOIprefix\doi{10.1145/3510003.3510113}.
\bibitem[{{Canonical Ltd.}(2026)}]{ubuntuvex}
\bibinfo{author}{{Canonical Ltd.}}, \bibinfo{year}{2026}.
\newblock \bibinfo{title}{Ubuntu {VEX} data}.
\newblock
  \bibinfo{howpublished}{\url{https://documentation.ubuntu.com/security/security-updates/vex/}}.
\newblock \bibinfo{note}{Accessed 27 November 2026}.
\bibitem[{Churakova et~al.(2025)Churakova, Ekstedt and
  Schmid}]{churakova2025vexed}
\bibinfo{author}{Churakova, Y.}, \bibinfo{author}{Ekstedt, M.},
  \bibinfo{author}{Schmid, L.}, \bibinfo{year}{2025}.
\newblock \bibinfo{title}{Vexed by {VEX} tools: Consistency evaluation of
  container vulnerability scanners}.
\newblock \bibinfo{howpublished}{arXiv preprint arXiv:2503.14388}.
\newblock \bibinfo{note}{Version 2, March 2026}.
\bibitem[{{Cybersecurity and Infrastructure Security
  Agency}(2022a)}]{cisa2022vexjustifications}
\bibinfo{author}{{Cybersecurity and Infrastructure Security Agency}},
  \bibinfo{year}{2022}a.
\newblock \bibinfo{title}{Vulnerability Exploitability eXchange ({VEX}) --
  Status Justifications}.
\newblock \bibinfo{type}{Technical Report}. CISA.
\newblock \URLprefix
  \url{https://www.cisa.gov/sites/default/files/2023-01/VEX_Status_Justification_Jun22.pdf}.
\bibitem[{{Cybersecurity and Infrastructure Security
  Agency}(2022b)}]{cisa2022vexusecases}
\bibinfo{author}{{Cybersecurity and Infrastructure Security Agency}},
  \bibinfo{year}{2022}b.
\newblock \bibinfo{title}{Vulnerability Exploitability eXchange ({VEX}) -- Use
  Cases}.
\newblock \bibinfo{type}{Technical Report}. CISA.
\newblock \URLprefix
  \url{https://www.cisa.gov/sites/default/files/2023-01/VEX_Use_Cases_Aprill2022.pdf}.
\bibitem[{{Cybersecurity and Infrastructure Security
  Agency}(2023)}]{cisa2023vexminimum}
\bibinfo{author}{{Cybersecurity and Infrastructure Security Agency}},
  \bibinfo{year}{2023}.
\newblock \bibinfo{title}{Minimum Requirements for Vulnerability Exploitability
  eXchange ({VEX})}.
\newblock \bibinfo{type}{Technical Report}. CISA.
\newblock \URLprefix
  \url{https://www.cisa.gov/sites/default/files/2023-04/minimum-requirements-for-vex-508c.pdf}.
\bibitem[{Dong et~al.(2019)Dong, Guo, Chen, Xing, Zhang and
  Wang}]{dong2019inconsistencies}
\bibinfo{author}{Dong, Y.}, \bibinfo{author}{Guo, W.}, \bibinfo{author}{Chen,
  Y.}, \bibinfo{author}{Xing, X.}, \bibinfo{author}{Zhang, Y.},
  \bibinfo{author}{Wang, G.}, \bibinfo{year}{2019}.
\newblock \bibinfo{title}{Towards the detection of inconsistencies in public
  security vulnerability reports}, in: \bibinfo{booktitle}{Proceedings of the
  28th USENIX Security Symposium}, pp. \bibinfo{pages}{869--885}.
\bibitem[{{European Parliament and Council of the European
  Union}(2024)}]{eu2024cra}
\bibinfo{author}{{European Parliament and Council of the European Union}},
  \bibinfo{year}{2024}.
\newblock \bibinfo{title}{Regulation ({EU}) 2024/2847 of the {European
  Parliament} and of the {Council} of 23 {October} 2024 on horizontal
  cybersecurity requirements for products with digital elements and amending
  regulations ({EU}) no 168/2013 and ({EU}) 2019/1020 and directive ({EU})
  2020/1828 ({Cyber Resilience Act})}.
\newblock \bibinfo{howpublished}{Official Journal of the European Union, L
  series, 20 November 2024,
  \url{https://eur-lex.europa.eu/eli/reg/2024/2847/oj}}.
\bibitem[{{Executive Office of the President}(2021)}]{eo14028}
\bibinfo{author}{{Executive Office of the President}}, \bibinfo{year}{2021}.
\newblock \bibinfo{title}{Executive order 14028: Improving the nation's
  cybersecurity}.
\newblock \bibinfo{howpublished}{Federal Register 86(93), 26633--26647, 17 May
  2021}.
\bibitem[{Landis and Koch(1977)}]{landis1977kappa}
\bibinfo{author}{Landis, J.R.}, \bibinfo{author}{Koch, G.G.},
  \bibinfo{year}{1977}.
\newblock \bibinfo{title}{The measurement of observer agreement for categorical
  data}.
\newblock \bibinfo{journal}{Biometrics} \bibinfo{volume}{33},
  \bibinfo{pages}{159--174}.
\newblock \DOIprefix\doi{10.2307/2529310}.
\bibitem[{Miller(2019)}]{miller2019explanation}
\bibinfo{author}{Miller, T.}, \bibinfo{year}{2019}.
\newblock \bibinfo{title}{Explanation in artificial intelligence: Insights from
  the social sciences}.
\newblock \bibinfo{journal}{Artificial Intelligence} \bibinfo{volume}{267},
  \bibinfo{pages}{1--38}.
\newblock \DOIprefix\doi{10.1016/j.artint.2018.07.007}.
\bibitem[{{National Telecommunications and Information
  Administration}(2021)}]{ntia2021sbom}
\bibinfo{author}{{National Telecommunications and Information Administration}},
  \bibinfo{year}{2021}.
\newblock \bibinfo{title}{The Minimum Elements For a Software Bill of Materials
  ({SBOM})}.
\newblock \bibinfo{type}{Technical Report}. U.S. Department of Commerce.
\newblock \URLprefix
  \url{https://www.ntia.gov/files/ntia/publications/sbom_minimum_elements_report.pdf}.
  \bibinfo{note}{12 July 2021}.
\bibitem[{Nguyen and Massacci(2013)}]{nguyen2013nvd}
\bibinfo{author}{Nguyen, V.H.}, \bibinfo{author}{Massacci, F.},
  \bibinfo{year}{2013}.
\newblock \bibinfo{title}{The (un)reliability of {NVD} vulnerable versions
  data: An empirical experiment on {Google Chrome} vulnerabilities}, in:
  \bibinfo{booktitle}{Proceedings of the 8th ACM SIGSAC Symposium on
  Information, Computer and Communications Security (ASIA CCS)}, pp.
  \bibinfo{pages}{493--498}.
\newblock \DOIprefix\doi{10.1145/2484313.2484377}.
\bibitem[{Nocera et~al.(2025)Nocera, Romano, Di~Penta, Francese and
  Scanniello}]{nocera2025sbomadoption}
\bibinfo{author}{Nocera, S.}, \bibinfo{author}{Romano, S.},
  \bibinfo{author}{Di~Penta, M.}, \bibinfo{author}{Francese, R.},
  \bibinfo{author}{Scanniello, G.}, \bibinfo{year}{2025}.
\newblock \bibinfo{title}{On the adoption of software bill of materials in
  open-source software projects}.
\newblock \bibinfo{journal}{Journal of Systems and Software}
  \bibinfo{volume}{230}, \bibinfo{pages}{112540}.
\newblock \DOIprefix\doi{10.1016/j.jss.2025.112540}.
\bibitem[{{OASIS}(2022)}]{oasis2022csaf}
\bibinfo{author}{{OASIS}}, \bibinfo{year}{2022}.
\newblock \bibinfo{title}{Common Security Advisory Framework Version 2.0}.
\newblock \bibinfo{type}{OASIS Standard}. OASIS Open.
\newblock \URLprefix
  \url{https://docs.oasis-open.org/csaf/csaf/v2.0/os/csaf-v2.0-os.html}.
\bibitem[{Olandt et~al.(2026)Olandt, Lum, de~Nysschen, Plutte, Kunz, Douglas,
  White, Prpi{\v{c}} and Lakkakula}]{openssf2026stateofvex}
\bibinfo{author}{Olandt, A.}, \bibinfo{author}{Lum, B.},
  \bibinfo{author}{de~Nysschen, C.}, \bibinfo{author}{Plutte, C.},
  \bibinfo{author}{Kunz, G.}, \bibinfo{author}{Douglas, J.},
  \bibinfo{author}{White, J.}, \bibinfo{author}{Prpi{\v{c}}, M.},
  \bibinfo{author}{Lakkakula, R.}, \bibinfo{year}{2026}.
\newblock \bibinfo{title}{Signal in the noise: An industry-wide perspective on
  the state of {VEX}}.
\newblock \bibinfo{howpublished}{OpenSSF blog,
  \url{https://openssf.org/blog/2026/01/08/signal-in-the-noise-an-industry-wide-perspective-on-the-state-of-vex/}}.
\bibitem[{{OpenVEX contributors}(2023)}]{openvex}
\bibinfo{author}{{OpenVEX contributors}}, \bibinfo{year}{2023}.
\newblock \bibinfo{title}{{OpenVEX} specification v0.2.0}.
\newblock \bibinfo{howpublished}{\url{https://github.com/openvex/spec}}.
\bibitem[{{Package URL contributors}(2024)}]{purlspec}
\bibinfo{author}{{Package URL contributors}}, \bibinfo{year}{2024}.
\newblock \bibinfo{title}{Package {URL} ({purl}) specification}.
\newblock
  \bibinfo{howpublished}{\url{https://github.com/package-url/purl-spec}}.
\bibitem[{Pashchenko et~al.(2018)Pashchenko, Plate, Ponta, Sabetta and
  Massacci}]{pashchenko2018vulnerable}
\bibinfo{author}{Pashchenko, I.}, \bibinfo{author}{Plate, H.},
  \bibinfo{author}{Ponta, S.E.}, \bibinfo{author}{Sabetta, A.},
  \bibinfo{author}{Massacci, F.}, \bibinfo{year}{2018}.
\newblock \bibinfo{title}{Vulnerable open source dependencies: Counting those
  that matter}, in: \bibinfo{booktitle}{Proceedings of the 12th ACM/IEEE
  International Symposium on Empirical Software Engineering and Measurement
  (ESEM)}, pp. \bibinfo{pages}{42:1--42:10}.
\newblock \DOIprefix\doi{10.1145/3239235.3268920}.
\bibitem[{Ponta et~al.(2018)Ponta, Plate and Sabetta}]{ponta2018beyond}
\bibinfo{author}{Ponta, S.E.}, \bibinfo{author}{Plate, H.},
  \bibinfo{author}{Sabetta, A.}, \bibinfo{year}{2018}.
\newblock \bibinfo{title}{Beyond metadata: Code-centric and usage-based
  analysis of known vulnerabilities in open-source software}, in:
  \bibinfo{booktitle}{Proceedings of the IEEE International Conference on
  Software Maintenance and Evolution (ICSME)}, pp. \bibinfo{pages}{449--460}.
\newblock \DOIprefix\doi{10.1109/ICSME.2018.00054}.
\bibitem[{Qian et~al.(2026)Qian, Cheng, Zhao, Chen, Zhang and
  Guo}]{qian2026certvex}
\bibinfo{author}{Qian, R.}, \bibinfo{author}{Cheng, Y.}, \bibinfo{author}{Zhao,
  H.}, \bibinfo{author}{Chen, M.}, \bibinfo{author}{Zhang, Y.},
  \bibinfo{author}{Guo, Z.}, \bibinfo{year}{2026}.
\newblock \bibinfo{title}{Machine-replayable audit evidence for ``not
  affected'' claims in software supply chains}.
\newblock \bibinfo{howpublished}{SSRN preprint}.
\newblock \DOIprefix\doi{10.2139/ssrn.7536812}.
\bibitem[{Rasheed et~al.(2026)Rasheed, McPhee, Patterson, MacDonell and
  Dietrich}]{rasheed2026hidden}
\bibinfo{author}{Rasheed, S.}, \bibinfo{author}{McPhee, M.},
  \bibinfo{author}{Patterson, L.}, \bibinfo{author}{MacDonell, S.},
  \bibinfo{author}{Dietrich, J.}, \bibinfo{year}{2026}.
\newblock \bibinfo{title}{Hidden dependencies and component variants in
  {SBOM}-based software composition analysis}.
\newblock \bibinfo{howpublished}{arXiv preprint arXiv:2604.21278}.
\bibitem[{{Red Hat Product Security}(2026a)}]{redhat2026changelog}
\bibinfo{author}{{Red Hat Product Security}}, \bibinfo{year}{2026}a.
\newblock \bibinfo{title}{Red hat security data changelog}.
\newblock \bibinfo{howpublished}{\url{https://access.redhat.com/node/7139789}}.
\newblock \bibinfo{note}{Accessed 27 November 2026}.
\bibitem[{{Red Hat Product Security}(2026b)}]{redhatsecuritydata}
\bibinfo{author}{{Red Hat Product Security}}, \bibinfo{year}{2026}b.
\newblock \bibinfo{title}{Security data}.
\newblock \bibinfo{howpublished}{\url{https://access.redhat.com/security/data}
  and \url{https://security.access.redhat.com/data/csaf/v2/vex/}}.
\newblock \bibinfo{note}{Accessed 28 November 2026}.
\bibitem[{Ruohonen et~al.(2025)Ruohonen, Abdullahi and
  Tiwari}]{ruohonen2025redhat}
\bibinfo{author}{Ruohonen, J.}, \bibinfo{author}{Abdullahi, S.},
  \bibinfo{author}{Tiwari, A.}, \bibinfo{year}{2025}.
\newblock \bibinfo{title}{Vulnerability patching across software products and
  software components: A case study of {Red Hat}'s product portfolio}.
\newblock \bibinfo{howpublished}{arXiv preprint arXiv:2509.13117}.
\bibitem[{Stalnaker et~al.(2024)Stalnaker, Wintersgill, Chaparro, Di~Penta,
  German and Poshyvanyk}]{stalnaker2024bomsaway}
\bibinfo{author}{Stalnaker, T.}, \bibinfo{author}{Wintersgill, N.},
  \bibinfo{author}{Chaparro, O.}, \bibinfo{author}{Di~Penta, M.},
  \bibinfo{author}{German, D.M.}, \bibinfo{author}{Poshyvanyk, D.},
  \bibinfo{year}{2024}.
\newblock \bibinfo{title}{{BOMs Away! Inside the Minds of Stakeholders}: A
  comprehensive study of bills of materials for software systems}, in:
  \bibinfo{booktitle}{Proceedings of the 46th IEEE/ACM International Conference
  on Software Engineering (ICSE)}, pp. \bibinfo{pages}{44:1--44:13}.
\newblock \DOIprefix\doi{10.1145/3597503.3623347}.
\bibitem[{{SUSE}(2026)}]{susecsaf}
\bibinfo{author}{{SUSE}}, \bibinfo{year}{2026}.
\newblock \bibinfo{title}{Security information in {CSAF} format}.
\newblock
  \bibinfo{howpublished}{\url{https://www.suse.com/support/security/csaf/}}.
\newblock \bibinfo{note}{Accessed 28 November 2026}.
\bibitem[{Thompson~III et~al.(2025)Thompson~III, Boshar, Vasserman and
  Votipka}]{thompson2025patchwork}
\bibinfo{author}{Thompson~III, R.E.}, \bibinfo{author}{Boshar, L.},
  \bibinfo{author}{Vasserman, E.Y.}, \bibinfo{author}{Votipka, D.},
  \bibinfo{year}{2025}.
\newblock \bibinfo{title}{Navigating the patchwork: Investigating the
  availability \& consistency of security advisories}, in:
  \bibinfo{booktitle}{Proceedings of the 2025 IEEE Secure Development
  Conference (SecDev)}.
\newblock \DOIprefix\doi{10.1109/SecDev66745.2025.00026}.
\bibitem[{Wunder et~al.(2024)Wunder, Aurich and Benenson}]{wunder2024csaf}
\bibinfo{author}{Wunder, J.}, \bibinfo{author}{Aurich, J.},
  \bibinfo{author}{Benenson, Z.}, \bibinfo{year}{2024}.
\newblock \bibinfo{title}{From chaos to consistency: The role of {CSAF} in
  streamlining security advisories}, in: \bibinfo{booktitle}{Proceedings of the
  2024 European Symposium on Usable Security (EuroUSEC)}, pp.
  \bibinfo{pages}{187--199}.
\newblock \DOIprefix\doi{10.1145/3688459.3688463}.
\bibitem[{Xia et~al.(2023)Xia, Bi, Xing, Lu and Zhu}]{xia2023sbom}
\bibinfo{author}{Xia, B.}, \bibinfo{author}{Bi, T.}, \bibinfo{author}{Xing,
  Z.}, \bibinfo{author}{Lu, Q.}, \bibinfo{author}{Zhu, L.},
  \bibinfo{year}{2023}.
\newblock \bibinfo{title}{An empirical study on software bill of materials:
  Where we stand and the road ahead}, in: \bibinfo{booktitle}{Proceedings of
  the 45th IEEE/ACM International Conference on Software Engineering (ICSE)},
  pp. \bibinfo{pages}{2630--2642}.
\newblock \DOIprefix\doi{10.1109/ICSE48619.2023.00219}.
\bibitem[{Xiao and Li(2026)}]{xiao2026vexage}
\bibinfo{author}{Xiao, Y.}, \bibinfo{author}{Li, B.}, \bibinfo{year}{2026}.
\newblock \bibinfo{title}{Do {VEX} claims age well? {L}ongitudinal validation
  of `not affected' and `fixed' statements against subsequent exploitation
  evidence}.
\newblock \bibinfo{journal}{Cybersecurity Advances} \bibinfo{volume}{3},
  \bibinfo{pages}{70--75}.
\newblock \DOIprefix\doi{10.68556/dg16ry68}.

\end{thebibliography}

\end{document}